\documentclass[a4paper,twoside]{article}

\usepackage{epsfig}
\usepackage{subcaption}
\usepackage{calc}
\usepackage{amssymb}
\usepackage{amstext}
\usepackage{amsmath}
\usepackage{amsthm}
\usepackage{multicol}
\usepackage{pslatex}
\usepackage{apalike}
\usepackage{algorithm2e}
\usepackage[bottom]{footmisc}

\usepackage{listings}
\usepackage{enumitem}
\usepackage{listings}
\usepackage{xcolor}

\lstdefinelanguage{SPARQL}{
  morekeywords={
    SELECT, WHERE, FILTER, OPTIONAL, GRAPH, UNION, PREFIX, BASE, ASK, CONSTRUCT, DESCRIBE, FROM, NAMED, ORDER, BY, LIMIT, OFFSET, DISTINCT, REDUCED, VALUES, BIND, SERVICE, MINUS, NOT, EXISTS
  },
  sensitive=true,
  morecomment=[l][\color{gray}\ttfamily]{\#},
  morestring=[b]",
}

\lstdefinestyle{sparqlStyle}{
  language=SPARQL,
  basicstyle=\small\ttfamily,
  keywordstyle=\color{blue}\ttfamily,
  stringstyle=\color{teal}\ttfamily,
  commentstyle=\color{gray}\ttfamily,
  breaklines=true,
  columns=fullflexible,
  keepspaces=true,
  frame=single,
  backgroundcolor=\color{white},
  numbers=none,
  numberstyle=\tiny\color{gray},
  stepnumber=1,
  firstnumber=1,
  numbersep=8pt,
  aboveskip=2pt,
  belowskip=2pt,  % reduce this to tighten space below
}

\lstdefinestyle{compact}{
  style=sparqlStyle,
  basicstyle=\tiny\ttfamily,
}

\usepackage{multirow}
\usepackage{wrapfig}
\usepackage{lineno}

\newcommand{\annonymous}{ANNONYMOUS}

\usepackage{caption}
\usepackage{url}
\usepackage{SCITEPRESS}     % Please add other packages that you may need BEFORE the SCITEPRESS.sty package.

\begin{document}

\title{Datalens: Semantic Discovery and Exploration of Machine Learning Resources Using Knowledge Graphs}

\author{\authorname{Aline Menin, Zachari Arnaud, Anaïs Ollagnier and Catherine Faron}
\affiliation{I3S Laboratory, Université Côte d’Azur, CNRS, Inria, Sophia Antipolis, France}
}
\pdfinfo{/Author (Aline Menin, Zachari Arnaud, Ana\string\357s Ollagnier, Catherine Faron)}


\abstract{%The abstract should summarize the contents of the paper and should contain at least 70 and at most 200 words. The text must be set to 9-point font size.
The rapid growth of publicly available machine learning (ML) resources has made the discovery and exploration of relevant datasets and models increasingly challenging. While repositories such as Hugging Face provide access to millions of resources, their metadata remain heterogeneous, incomplete, and weakly structured, limiting advanced search and exploration capabilities.
In this paper, we present Datalens, a semantic approach for discovery and exploration of ML resources published on the Web. Datalens combines an OWL ontology and a task-oriented SKOS thesaurus to provide a unified semantic layer over ML metadata, and is instantiated as an RDF knowledge graph (KG) describing datasets and models from the Hugging Face ecosystem. The KG explicitly represents tasks, provenance relationships, usage indicators, and links to external resources.
We demonstrate the utility of our approach through competency-question-driven exploration scenarios implemented as SPARQL queries and interactive visualizations. These scenarios illustrate how semantic technologies support multi-criteria resource discovery, provenance exploration, and repository-level analysis. Our results show how KGs facilitate the exploration of relationships between ML resources while revealing important limitations in repository metadata coverage and quality.}

\onecolumn \maketitle \normalsize \setcounter{footnote}{0} 
\thispagestyle{plain} % TBR
\vfill

\section{\uppercase{Introduction}}
\label{sec:introduction}

In recent years, the Web has become the primary medium for publishing and sharing machine learning (ML) resources. Platforms such as Hugging Face, Kaggle, and Papers with Code expose millions of datasets, models, and associated artifacts, creating an increasingly rich but fragmented ecosystem for ML resource discovery. Although these Web repositories provide search and filtering interfaces, they rely on heterogeneous metadata schemas and isolated information models. They offer limited support for exploring relationships between resources, such as provenance links, training dependencies, task associations, software libraries, licensing conditions, or connections to scientific publications. Consequently, discovering and exploring ML resources across the Web remains challenging, particularly when users need to combine multiple metadata dimensions or understand how resources are related.

Numerous efforts have addressed dataset and resource discovery through query processing, ranking strategies, metadata management, and search interfaces~\cite{chapman2020dataset,paton_dataset_2023,eleftherios2020survey,michalis2020content,castelo2021auctus}. However, existing approaches primarily focus on retrieving individual resources and provide limited support for semantic exploratory navigation across the rich network of relationships connecting datasets, models, tasks, software libraries, provenance information, and scholarly publications.

Semantic Web technologies provide a natural foundation for addressing these challenges. By representing ML resources and their metadata as a knowledge graph (KG), heterogeneous information can be integrated into a unified semantic representation that supports expressive querying, relationship exploration, and interoperability. Unlike conventional repository interfaces, which primarily return isolated search results, KGs enable users to navigate interconnected resources and analyze repository ecosystems through their semantic relationships. Moreover, by relying on standard and shared vocabularies, they provide a foundation for integrating resources originating from multiple Web repositories.

In this paper, we present Datalens, a semantic approach supporting the discovery, exploration, and analysis of ML resources published on the Web through an OWL ontology, a SKOS thesaurus, and an RDF KG. Our contributions are fourfold:

\begin{itemize}
    \item A semantic model for representing ML resources and their metadata, including tasks, provenance links, usage indicators, and scholarly references.
    
    \item A large-scale RDF KG describing datasets and models from the Hugging Face repository.
    
    \item A SKOS representation of ML task concepts supporting semantic organization, querying, and interoperability.
    
    \item A collection of competency-question-driven querying and visualization scenarios demonstrating multi-criteria resource discovery, provenance exploration, ecosystem exploration, and repository-level analysis.

\end{itemize}

The remainder of this paper is organized as follows. Section~\ref{sec:relatedwork} reviews related work on modeling and exploring ML resources. Section~\ref{sec:cq} introduces the competency questions guiding the semantic model, elicited through questionnaires with data practitioners. Section~\ref{sec:ontology} presents the proposed semantic model, including the OWL ontology and SKOS thesaurus. Section~\ref{sec:kg} describes the construction of the KG from Hugging Face resources. Section~\ref{sec:validation} illustrates the capabilities of the proposed approach through expert validation and competency-question-driven exploration scenarios. Section~\ref{sec:discussion} discusses the results, limitations, and future work. Finally, Section~\ref{sec:conclusion} concludes the paper.

%---------------------------------------------------------------
\section{Related Work}
\label{sec:relatedwork}
%---------------------------------------------------------------

\subsection{Semantic Models for ML Resources}

Established Semantic Web vocabularies, notably DCAT and PROV-O, provide foundational frameworks for representing dataset metadata and provenance. Together, these vocabularies offer complementary capabilities: DCAT supports dataset-level discovery~\cite{dcat3}, while PROV-O enables the representation of processes and interactions underlying the creation and use of resources~\cite{prov}.

Building upon these foundations, several semantic models have been proposed to describe machine learning resources and workflows. ML-Schema~\cite{mlschema} introduces a top-level ontology providing a standardized representation of ML metadata, covering datasets, algorithms, implementations, models, experiments, and evaluation outcomes. Similarly, MLSO~\cite{dasoulas2024mlsea} focuses on reproducibility and experiment tracking through a detailed representation of ML workflows, including tasks, algorithms, hyperparameters, training procedures, and evaluation results. A particular strength of MLSO lies in its support for describing experiment provenance and reproducibility.

These approaches provide rich conceptual models of the ML lifecycle and constitute important foundations for semantic interoperability. However, their primary objective is the representation of ML processes and experiments rather than the exploration and discovery of large-scale collections of ML resources. Datalens builds upon these efforts by focusing on repository-oriented resource discovery and exploration, integrating metadata describing datasets, models, tasks, provenance relationships, usage indicators, and scholarly references within a unified semantic framework.

\subsection{KGs for ML Resource Discovery}

Several KG approaches have demonstrated the value of structured representations for organizing and exploiting ML resources.

HuggingKG~\cite{chen_benchmarking_2025} constructs a large-scale graph from the Hugging Face ecosystem, integrating datasets, models, users, and tasks into a unified graph structure. The resulting graph is primarily designed to support graph learning applications such as recommendation, classification, and model tracing. While HuggingKG demonstrates the usefulness of graph representations for ML repositories, it relies on a platform-specific schema and focuses on representation learning tasks. In contrast, Datalens adopts Semantic Web standards to support semantic interoperability, expressive querying, and exploration of resource metadata and provenance relationships.

Linked Papers with Code (LPWC)~\cite{farber_linked_2023} transforms Papers with Code into an RDF KG describing ML publications, methods, datasets, models, repositories, and evaluation results. LPWC is primarily centered on the scholarly ML ecosystem and supports applications such as research analysis, recommender systems, and integration with scholarly KGs. In contrast, Datalens adopts a resource-centric perspective in which datasets and models constitute the primary entities of interest. This enables the explicit representation of relationships such as training dependencies, resource derivation, licensing information, modalities, and usage indicators, supporting discovery and exploration scenarios within ML repositories.

Focusing on task-oriented recommendation, Liu et al.~\cite{liu_taskoriented_2023} propose MLTaskKG, a KG constructed from PapersWithCode resources to recommend ML libraries and implementations for a given task. While effective for task-driven recommendation, the graph is built from information extraction pipelines and relies on a custom schema tailored to recommendation objectives.

Tasks constitute an important dimension for organizing ML resources. Existing platforms such as Hugging Face and PapersWithCode explicitly associate tasks with datasets and models, and LPWC further represents task--subtask relationships within its ontology. However, these categorizations are generally embedded within platform-specific metadata structures. Datalens complements these efforts through a SKOS-based representation of task concepts that supports semantic navigation and querying while integrating tasks with provenance, metadata, and repository exploration mechanisms.

% \subsection{KGs for Data Discovery}

% Beyond ML-specific applications, KGs have also been proposed to support dataset discovery and exploration. KGLac~\cite{helal_demonstration_2021} represents data lakes as KGs connecting datasets, tables, and columns through semantic and structural relationships such as similarity, inclusion dependencies, and schema alignments. Similarly, Aurum~\cite{castro_fernandez_aurum_2018} models datasets and their relationships based on schema similarity, joinability, and content overlap to support data discovery and integration. While these approaches enable effective exploration of data collections, they focus on structural properties of datasets and do not explicitly represent ML-specific concepts such as models, tasks, training dependencies, or provenance relationships.

\subsection{Summary}

Overall, existing work has proposed either semantic models for representing ML resources and workflows, or KGs supporting scholarly analysis, recommendation, and graph mining. However, comparatively less attention has been devoted to semantic representations specifically designed to support the discovery, exploration, and analysis of ML resources within large-scale Web repositories. In particular, existing approaches provide limited support for jointly exploring heterogeneous metadata, provenance relationships, usage indicators, and scholarly references through a unified semantic representation. Datalens addresses this gap by introducing a resource-centric KG that integrates these complementary dimensions to support semantic querying, exploratory navigation, and repository-level analysis of ML resources.

%---------------------------------------------------------------
\section{From User Needs to Competency Questions}
\label{sec:cq}
%---------------------------------------------------------------

To ground our approach in real user needs, we derived competency questions (CQs) from an empirical analysis of ML resource discovery practices. We conducted a questionnaire-based user study with six practitioners working in NLP, Knowledge Engineering, and Software Engineering to identify their needs, habits, and challenges when searching for datasets and models in Web repositories. The results indicate that resource selection is primarily guided by metadata such as tasks, data modalities, licensing conditions, languages, size, and compatibility with existing resources. Participants reported difficulties when identifying and evaluating relevant resources. In particular, they highlighted issues related to incomplete and inconsistent metadata, ambiguous task descriptions, limited support for combining multiple selection criteria, and difficulties understanding how resources are related through reuse and derivation processes. These observations are consistent with limitations identified in the literature~\cite{paullada2021data}, including fragmented metadata representations and insufficient support for exploration beyond keyword-based search.

The study findings suggest the need for mechanisms that support not only multi-criteria resource discovery, but also exploration of relationships between resources and analysis of repository contents. Based on these requirements, we formulated a set of CQs to guide the design and validation of the KG. The CQs presented below illustrate representative discovery, exploration, and repository analysis scenarios supported by the proposed semantic model.

%\am{Obs.: modified the CQ1 and exchanged with CQ2. The previous version did not show any gain regarding HuggingFace repo, the current version shows the interest of connections within the graph. I extended CQ4 to show that we can also study the repository itself, like regarding metadata coverage and resources popularity.}
\begin{enumerate}[label=\bfseries CQ\arabic*]

    \item \textit{Which ML resources satisfy a combination of technical, legal, and contextual constraints?}
    \label{cq1}
    
    This CQ captures a multi-criteria resource discovery scenario in which practitioners search for datasets and models by combining heterogeneous metadata dimensions such as task, modality, licensing conditions, language, size, libraries, or usage indicators. Such queries require the ability to semantically combine multiple metadata facets within a unified query framework.

    \item \textit{Which datasets, models, libraries, and publications constitute the ecosystem surrounding a given ML task?}
    \label{cq2}
    
    This CQ focuses on the exploration of relationships between datasets, models, tasks, publications, libraries, and other metadata dimensions. It supports understanding how resources are organized around particular application domains or task families and enables navigation across interconnected resources.
    
    \item \textit{How are ML resources connected through training, derivation, and reuse relationships?}
    \label{cq3}
    
    This CQ captures the dependencies and provenance relationships between ML resources, such as which datasets were used to train specific models, how datasets derive from other datasets, or how models evolve through fine-tuning and other transformation processes. Such information provides valuable insights into the origin, evolution, and downstream use of resources.

    \item \textit{What insights can be derived from the structure, metadata, and usage characteristics of a large Web repository?}
    \label{cq4}
    
    This CQ captures repository-level analysis scenarios. Examples include identifying the most widely adopted resources, analyzing metadata coverage, studying the distribution of tasks and modalities, or exploring the prevalence of provenance relationships and licensing conditions. Such analyses provide insights into the structure, evolution, and quality of the repository.

\end{enumerate}

% --------------------------------------------------------
\section{Datalens (DL) Semantic Model}
\label{sec:ontology}
% --------------------------------------------------------

\begin{figure*}[h]
    \centering
    \includegraphics[width=\textwidth]{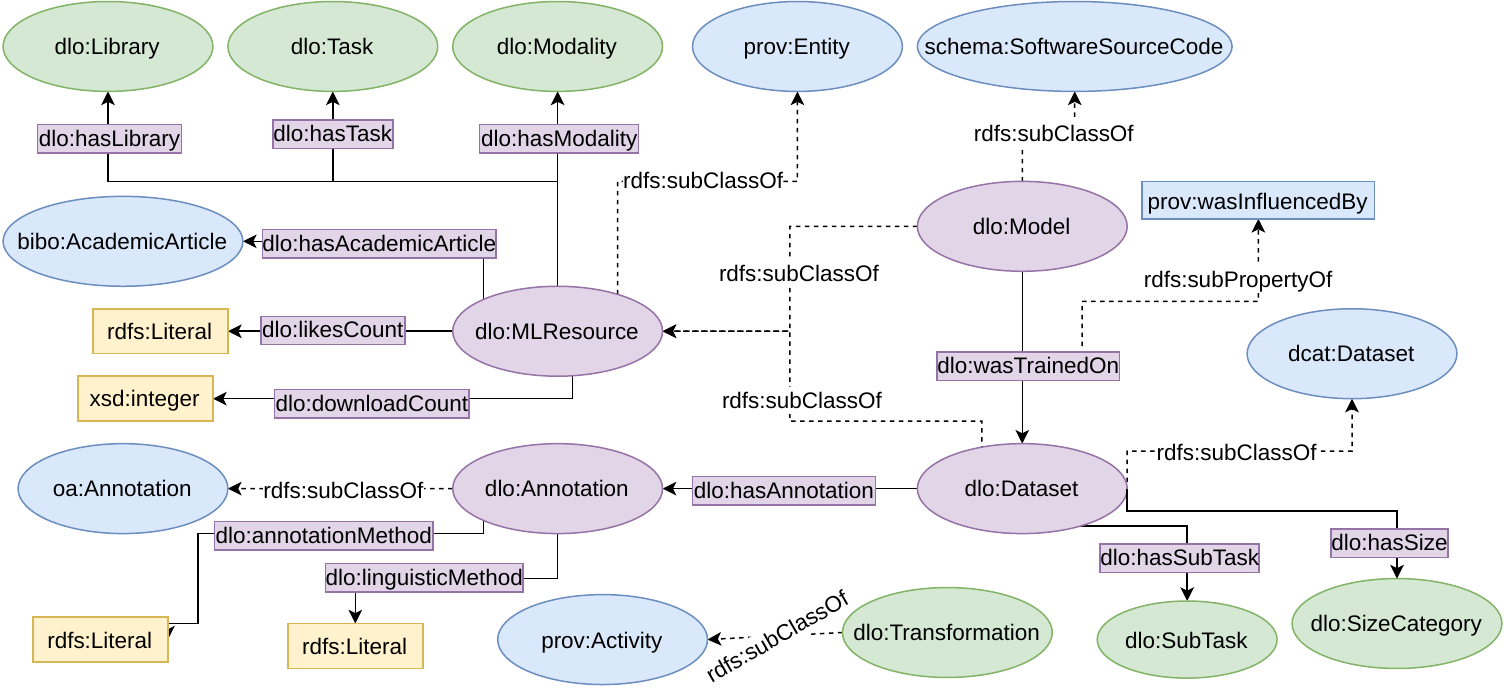}
    \caption{Overview of the Datalens Semantic Model. Green nodes represent DLO classes for which we defined a SKOS concept scheme gathering its instances. Blue nodes represent classes and properties from external vocabularies. Purple nodes represent DLO classes and properties.}
    \label{fig:ontology}
\end{figure*}

Building upon established vocabularies, we propose the Datalens (DL) semantic model (Fig.~\ref{fig:ontology}), comprising an OWL ontology (DLO) describing the relationships between key metadata facets of ML resources and a SKOS thesaurus (DLT) capturing the tasks for which these resources are used. The DL semantic model provides a Semantic Web representation of ML resources to facilitate their discovery, exploration, and interoperability across Web repositories. Hereafter, we detail the rationale and modeling approach for each facet, namely: resource description, resources relationships and provenance, task semantics, annotations, and the linked data perspective.

\subsection{Core ML Resource Description}

The resource description facet captures the descriptive metadata used to identify and characterize ML resources, including information such as identifier, author, size, and modality. Datasets are primarily modeled using the DCAT vocabulary, where each dataset is represented as a \texttt{dcat:Dataset}. Additional properties were introduced to represent structural characteristics, notably dataset size expressed in terms of records count via a \texttt{dlo:hasSize} property. Models are represented through the \texttt{dlo:Model} class, defined as a subclass of \texttt{schema:SoftwareSourceCode}, reflecting the distribution and reuse of models as executable software resources, typically including source code, configuration files, and serialized weights that can be executed within ML frameworks. %Modeling them as software source code therefore enables alignment with existing Web standards for describing reusable computational artifacts. 
% To further characterize models, we introduce the \texttt{dlo:ModelArchitecture} class, representing the underlying architectural family of the model (e.g., Transformer, CNN, RNN). Model architectures are linked to models through the \texttt{dlo:hasModelArchitecture} property.

Both datasets and models may be associated with software libraries through a \texttt{dlo:hasLibrary} property. In the case of models, libraries typically correspond to frameworks or dependencies required for training or deployment (e.g., PyTorch or TensorFlow). For datasets, libraries may refer to tools used for their creation, preprocessing, or access (e.g., Pandas or Datasets). In addition, each resource is associated with a modality through a \texttt{dlo:hasModality} property, representing the type of data processed or produced by a dataset or model (e.g., text, image, audio, or tabular data). Modalities characterize the nature of the information involved in ML tasks and constitute an important criterion for resource discovery. To support the exploration of resources based on community adoption and usage, we define properties describing the popularity of datasets and models within their hosting repositories. Specifically, we introduce the properties \texttt{dlo:downloadCount} and \texttt{dlo:likesCount}, capturing Web repository usage indicators corresponding to the number of downloads and user likes associated with each resource.

To promote consistency and interoperability, we define SKOS thesauri representing the possible size categories (instances of class \texttt{dlo:SizeCategory}), modalities (\texttt{dlo:Modality}), and libraries (\texttt{dlo:Library}). Descriptions of modalities and size categories were retrieved from the Hugging Face API, while definitions of libraries were manually obtained from their respective official documentation sources.

\subsection{Provenance Relationships}

Relationships between ML resources constitute an important source of contextual information for understanding how datasets and models are connected throughout the ML lifecycle. In particular, provenance relationships provide insights into model training dependencies, dataset reuse, and resource derivation processes, supporting traceability, reproducibility, and exploration of ML resources within Web repositories.

To represent these relationships, we build upon the PROV-O ontology. The relationship between models and the datasets used during training is represented through the property \texttt{dlo:wasTrainedOn}, defined as a sub-property of \texttt{prov:wasInfluencedBy}. This relation explicitly captures the influence of datasets on model generation and enables the identification of models trained using a given dataset, or conversely, datasets contributing to specific models.

In addition, relationships between datasets or models are represented using the \texttt{prov:wasDerivedFrom} property, describing the derivation process between resources. To further contextualize these derivations, we introduce the \texttt{dlo:Transformation} class, defined as a subclass of \texttt{prov:Activity}, to represent the transformation activity responsible for generating a derived ML resource. Transformation types are organized via a SKOS thesaurus including operations such as merging, filtering, augmentation, and fine tuning. This representation enables tracing ML resource lineage and understanding how resources evolve or are reused across ML workflows.

\begin{figure*}[!h]
    \centering
    \includegraphics[width=\linewidth]{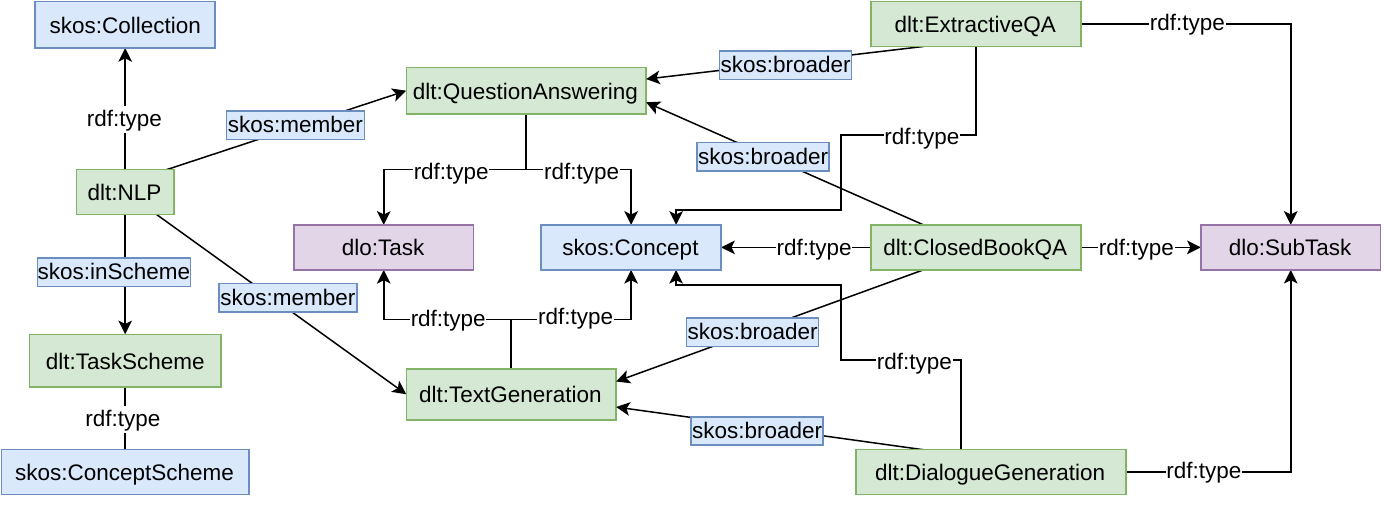}
    \caption{Example of task hierarchy as defined in the DL SKOS Thesauri. Blue nodes represent SKOS classes and properties, green nodes represent DLT concepts, and purple nodes represent DLO classes.}
    \label{fig:skos}
\end{figure*}

\subsection{Task Semantics}

Tasks constitute an important dimension for organizing and discovering ML resources. Platforms such as Hugging Face and Papers with Code associate datasets and models with both high-level task categories and more specific task identifiers. However, these task descriptions are represented as metadata labels and do not provide an explicit, reusable semantic structure describing relationships between tasks. As a result, resources associated with related tasks remain difficult to explore collectively, and task-based querying is limited to the labels explicitly assigned to individual resources. To support semantic organization and navigation of ML resources, we constructed a SKOS thesaurus describing ML task concepts and their relationships. The thesaurus was initialized from task categories and task identifiers extracted from Hugging Face metadata, which provide broad coverage of the ML resources represented in our KG. While Hugging Face provides definitions for a subset of high-level tasks, relationships between tasks and sub-tasks are not explicitly represented, and sub-task definitions are generally absent. To enrich the resulting vocabulary, we complemented the extracted metadata with definitions obtained from external resources including Wikidata, DBpedia, and Wikipedia.

Hierarchical relationships between tasks and sub-tasks were derived from their observed associations within repository metadata and subsequently refined through manual review. The resulting thesaurus contains 56 task concepts and 74 sub-task concepts linked through \texttt{skos:broader} relationships. The thesaurus supports poly-hierarchical structures, allowing a sub-task to be associated with multiple broader tasks. For instance, as shown in Figure~\ref{fig:skos}, the sub-task \textit{Closed Book QA} is associated with both \textit{Text Generation} and \textit{Question Answering}. To integrate these concepts within the ontology, we define the classes \texttt{dlo:Task} and \texttt{dlo:SubTask}, corresponding to high-level tasks and finer-grained sub-tasks, respectively. These concepts are associated with datasets and models through the properties \texttt{dlo:hasTask} and \texttt{dlo:hasSubTask}.

\subsection{Dataset Annotations}
This facet captures information about the annotation processes used to create or enrich datasets. Such information provides important context regarding how data instances were labeled, categorized, or otherwise annotated, and can directly influence dataset quality, reliability, and suitability for specific ML tasks. Annotation methodologies are also relevant for assessing the granularity of labels, potential sources of bias, and the overall trustworthiness of a dataset.

Annotation information is represented through the \texttt{dlo:Annotation} class, defined as a subclass of \texttt{oa:Annotation} from the W3C Web Annotation vocabulary. Additional details about the annotation process are captured through properties such as \texttt{dlo:annotationMethod} and \texttt{dlo:linguisticMethod}. Datasets are linked to annotation descriptions through the \texttt{dlo:hasAnnotation} property.

\subsection{Scientific Publications}

ML resources published on the Web are frequently accompanied by references to scientific publications describing their construction, evaluation, or intended use. Capturing these references enriches resource descriptions with additional scientific context while enabling interoperability with existing scholarly information systems and Linked Open Data resources. Rather than modeling the scholarly ecosystem itself, the proposed semantic model explicitly represents links between ML resources and their associated publications, allowing users to navigate from datasets and models to the corresponding scientific literature.

To represent these links, we reuse the BIBO vocabulary (\textit{Bibliographic Ontology}). Publications are modeled as instances of \texttt{bibo:AcademicArticle} and associated with datasets and models through the property \texttt{dlo:hasAcademicArticle}. Each publication is further described using persistent identifiers through \texttt{dcterms:identifier}, including arXiv identifiers, Papers with Code identifiers, and other bibliographic references, while DOIs are represented using \texttt{bibo:doi}. Links to publisher pages are captured through \texttt{dcterms:publisher}, enabling straightforward integration with external scholarly knowledge graphs, bibliographic infrastructures, and other Linked Data resources.

\section{DL-based KG for Hugging Face}\label{sec:kg}

By using the proposed DL semantic model, we built an RDF KG describing datasets and models from the Hugging Face repository. Metadata were collected using the platform's public API, which resulted JSON comprises metadata describing datasets and models, including identifiers, authorship information, timestamps, usage statistics, tags, tasks, modalities, licenses, and external references such as PapersWithCode identifiers. We pre-processed and normalized the metadata to align with the DL semantic model, which includes harmonizing heterogeneous metadata fields, extracting and restructuring task-related information. To ensure interoperability, known entities are aligned with external standards through URI canonicalization: languages are mapped to Lexvo (ISO 639), regions to GeoNames, formats to IANA media types, and licenses to SPDX or Creative Commons URIs. Finally, we generate deterministic identifiers for RDF resources to ensure reproducibility, avoid duplication, and support consistent graph construction.
Data lifting is done via a rule-based process using xR2RML~\cite{priayatna2021morphxr2rml}. The lifting rules define declarative mappings between JSON metadata and OWL/SKOS concepts. 

\begin{figure*}[!h]
	\centering
	\includegraphics[width=\textwidth]{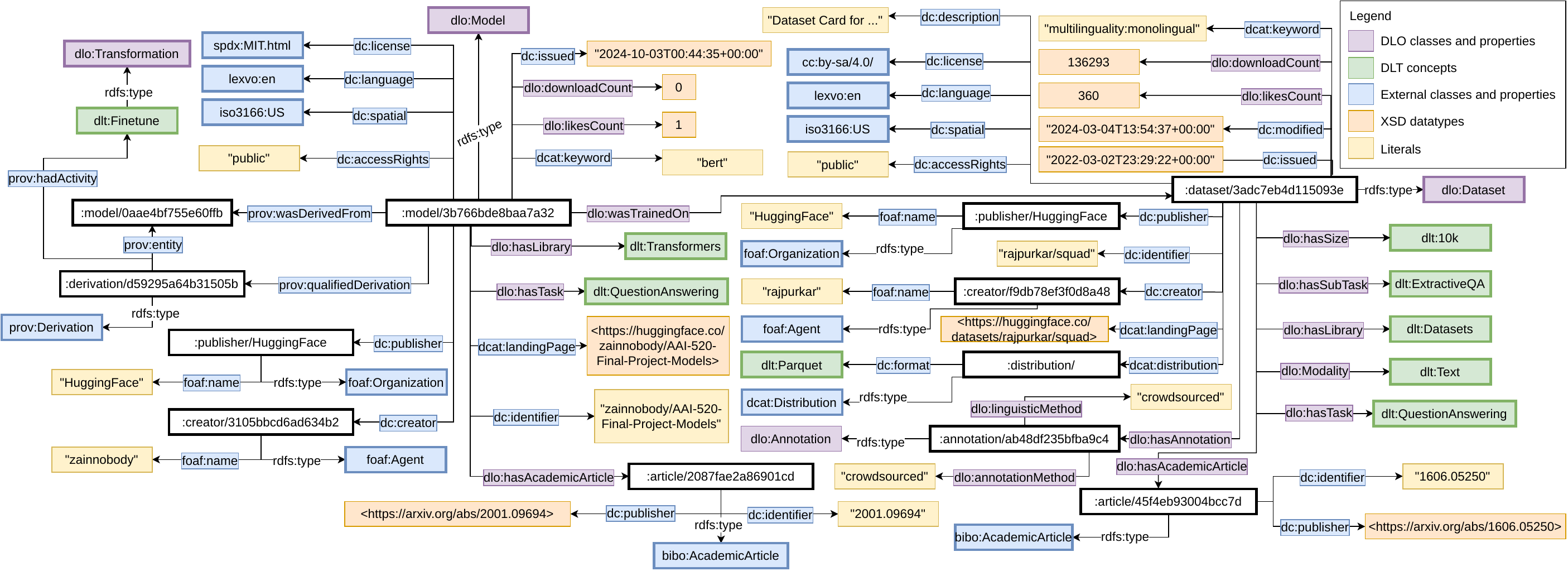}
	\caption{Overview of ML resources description and relationships as represented within the KG. Colored nodes represent DL SKOS concepts (green), DL OWL classes (orange), external URIs (blue), and external ontologies' classes (violet). 
 }
	\label{fig:kg}
\end{figure*}

\begin{table}[!h]
\caption{KG resource stats.}
\centering

\begin{tabular}{c|r}
    \textbf{Metric} & \textbf{Count} \\ \hline
    Nb. of triples & 62,148,769 \\
    Nb. of datasets & 968,167  \\ 
    Nb. of models & 2,812,643  \\
    Nb. of tasks & 56  \\
    Nb. of sub-tasks & 74 \\ \hline
\end{tabular}

\label{tab:kg-resources}
\end{table}

The resulting KG comprises 62,148,769 RDF triples\footnote{The KG is publicly accessible through a SPARQL endpoint at \url{\annonymous}}. Table~\ref{tab:kg-resources} gives the number of described datasets, models, and tasks, while Figure~\ref{fig:kg} presents and extraction of the KG, showing how models and datasets are described and linked together.

% --------------------------------------------------------
\section{Evaluation and Exploration}
\label{sec:validation}
% --------------------------------------------------------

We evaluate Datalens through two complementary perspectives. First, we assess the plausibility of the task thesaurus through expert validation. Second, we demonstrate the discovery, exploration, and repository analysis capabilities enabled by the proposed semantic model through representative CQs scenarios.

\subsection{Expert Validation}

To assess the relevance of the inferred hierarchical associations, we conducted an expert evaluation involving IT researchers and developers. Participants were asked to rate each task–sub-task association using a 5-point Likert scale reflecting their level of agreement. Then, they were asked to indicate their confidence in each response using a 5-point Likert scale, and to suggest alternative associations to the given task.

The evaluation comprised two online questionnaires, each comprising 32 task–sub-task associations. We collected 6 responses in total, three for each questionnaire. Participants familiarity with Hugging Face varied from somewhat to extremely familiar, with half of them being moderately familiar with the platform. They reported to use it frequently, with usages varying from everyday (n=2), to once a week (n=1), once a month (n=1), once a year (n=1) and one participant reported to use it less then once a year. They reported searching for datasets and models once a week (n=3), once a year (n=2), and everyday (n=1). Two participants identified themselves as ML experts, two reported an advanced level of expertise, one an intermediate level, and one a beginner level.  

\begin{figure}[!h]
	\centering
	\includegraphics[width=\linewidth]{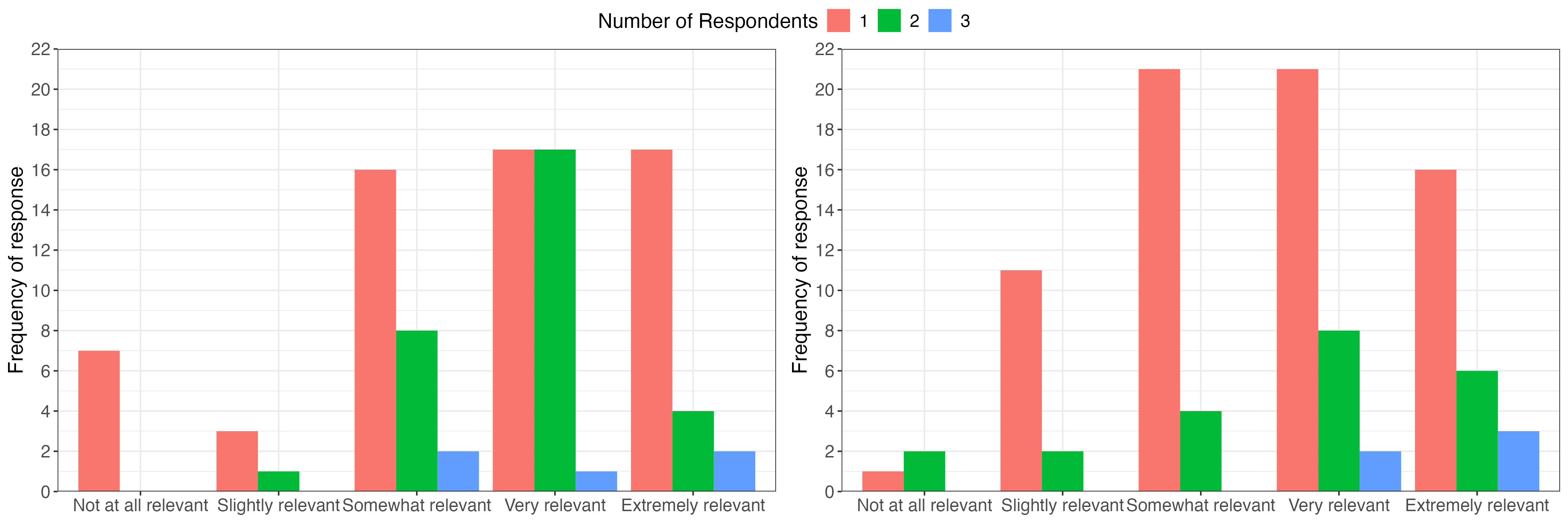}
	\caption{Distribution of responses across agreement levels.}
	\label{fig:agreement}
\end{figure}

Participants considered most associations to be very or extremely relevant (Figure~\ref{fig:agreement}), suggesting that the proposed hierarchy is generally semantically consistent. However, the level of consensus decreases when considering agreement shared by at least two participants. Furthermore, participants in Group 1 seemed to agree more often than those in Group 2, which may reflect differences in the semantic clarity of the evaluated associations or variations in participants’ backgrounds and expertise.

The evaluation further provided useful insights for refining the hierarchy, including suggestions for alternative associations and possible improvements. For example, P1, an ML expert, suggested modeling Masked Language Modeling as a subtask of Text Classification, while P2, with advanced expertise in machine learning, proposed representing Text Scoring as a subtask of Text Ranking.

\subsection{Exploration Scenarios}

To illustrate the discovery, exploration, and analysis capabilities enabled by Datalens, we implemented the CQs presented in Section~\ref{sec:cq} as SPARQL queries and visualized the results using VENUS~\cite{menin2026venus}\footnote{An interactive version of these visualizations is available at \annonymous}. The following scenarios demonstrate how the proposed semantic model and KG support representative Web-based ML resource exploration tasks.

\subsubsection{Multi-criteria discovery of ML resources} 

This scenario illustrates the use of Datalens to discover ML resources based on multiple criteria, as captured by \ref{cq1}. Listing~\ref{lst:cq1-sparql} presents the SPARQL query retrieving datasets associated with the task concept \texttt{dlt:QuestionAnswering} (QA). The query further refines the search by combining additional semantic constraints, restricting the results to datasets associated with the modality concept \texttt{dlt:Audio} and having a license specified through the \texttt{dcterms:license} property. Although this implementation focuses on \texttt{dlt:QuestionAnswering} and \texttt{dlt:Audio}, the query can be readily adapted by replacing the corresponding concepts with any other concepts represented in the thesaurus. This query illustrates the ability of the DL semantic model to support multi-criteria resource discovery through the combination of heterogeneous metadata dimensions within a unified query structure. Such filtering can be achieved without relying on repository-specific keyword conventions or complex query formulations. The query returned 52 datasets matching the specified criteria, together with contextual metadata including dataset names, descriptions, and links to their Hugging Face pages.

\begin{lstlisting}[style=sparqlStyle, caption={SPARQL query to search for ML resources using multiple criteria.}, label={lst:cq1-sparql}, float=!h]
SELECT * WHERE {
    # Filters
    ?datasetURI a dlo:Dataset ; 
        dlo:hasTask dlt:QuestionAnswering ; 
        dlo:hasModality dlt:Audio ;
    	dcterms:license ?license .
    
    # Descriptive information
    ?datasetURI	dcterms:identifier ?datasetName ; 
        dcterms:description ?description ; 
        dcat:landingPage ?sourceUrl .
}
\end{lstlisting}

\begin{figure}[!h]
    \centering
    \includegraphics[width=\linewidth]{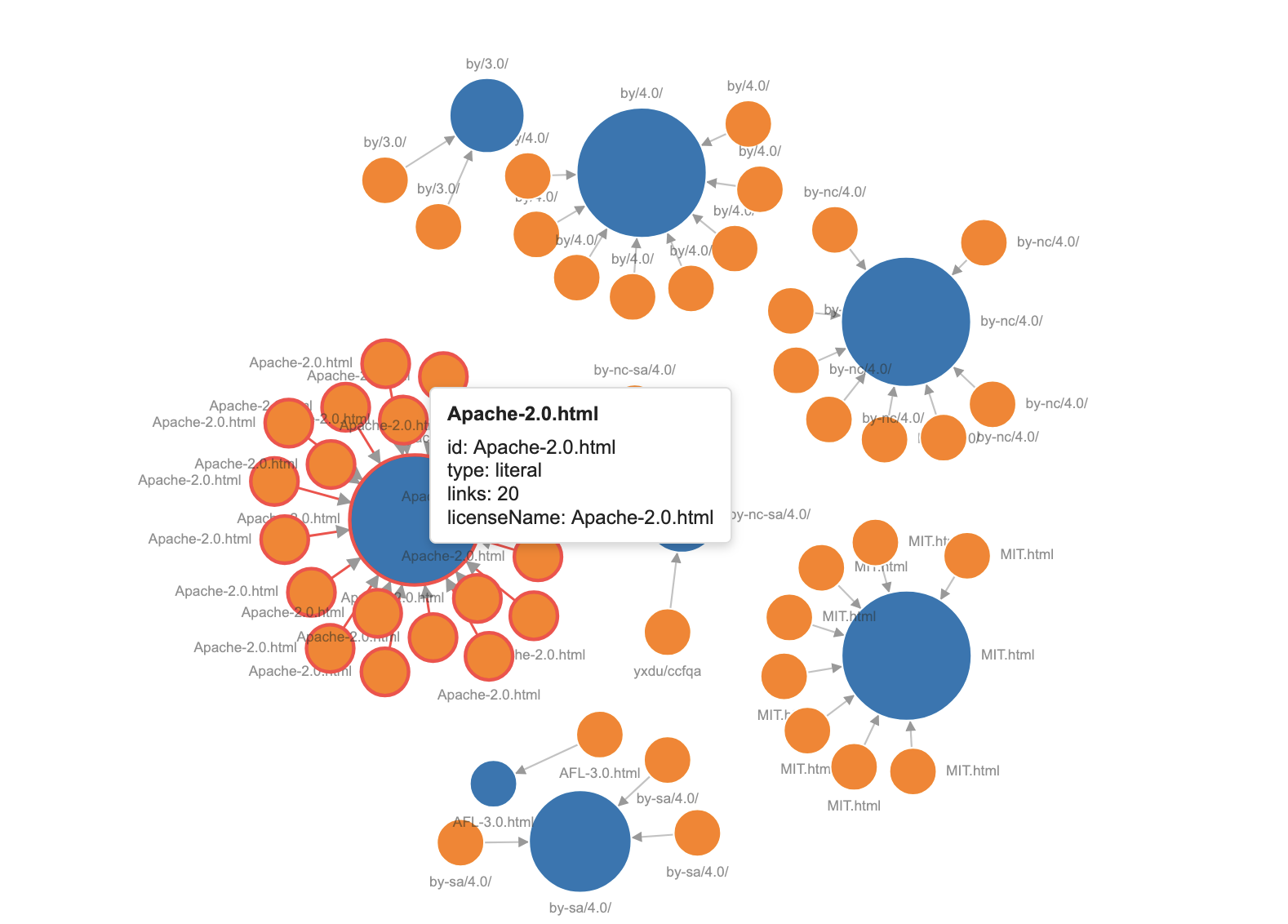}
    \caption{Visualization of the results of \ref{cq1}, showing the relationship between audio datasets and licenses.}
    \label{fig:cq1-vis}
\end{figure}

Figure~\ref{fig:cq1-vis} presents a graph-based visualization of the query results, highlighting the relationships between the retrieved datasets (orange nodes) and their associated licenses (blue nodes). Node size is proportional to the number of associations represented in the graph; for example, larger license nodes indicate licenses shared by a greater number of datasets. This visualization enables practitioners to quickly identify the licensing conditions most commonly associated with resources matching their search criteria. In this example, Apache~2.0 appears as the most frequently used license among audio datasets supporting question answering tasks.

\begin{lstlisting}[style=sparqlStyle, caption={SPARQL query to retrieve resources and semantic relationships for a given ML task.}, label={lst:cq2-sparql}]
SELECT DISTINCT * WHERE {
    ?resource 
        dlo:hasTask dlt:QuestionAnswering ;
    	dlo:downloadCount ?downloads .
           
    VALUES ?p {
        dlo:hasLibrary
        dlo:hasAcademicArticle
        dcterms:license
        dlo:hasTask
        dlo:hasSubTask
        dlo:hasModality
        prov:wasDerivedFrom
        dlo:wasTrainedOn
    }

    ?resource ?p ?relation .
    
    FILTER (?downloads > 10000)
}
\end{lstlisting}

\subsubsection{Exploring resources associated with an ML task}

This scenario illustrates how Datalens supports the exploration of resources and their semantic relationships for a given ML task, as captured by \ref{cq2}. Listing~\ref{lst:cq2-sparql} presents a SPARQL query retrieving dataset and models associated with the task concept \texttt{dlt:QuestionAnswering} and explores their relationships with other entities represented in the KG. To focus on widely adopted resources and improve readability, the query is restricted to resources with more than 10,000 downloads. It then retrieves a set of relevant semantic relationships, including associated libraries, scientific publications, licenses, tasks, sub-tasks, modalities, provenance links, and training datasets. The query returned 944 results.

\begin{figure}
    \centering
    \includegraphics[width=\linewidth]{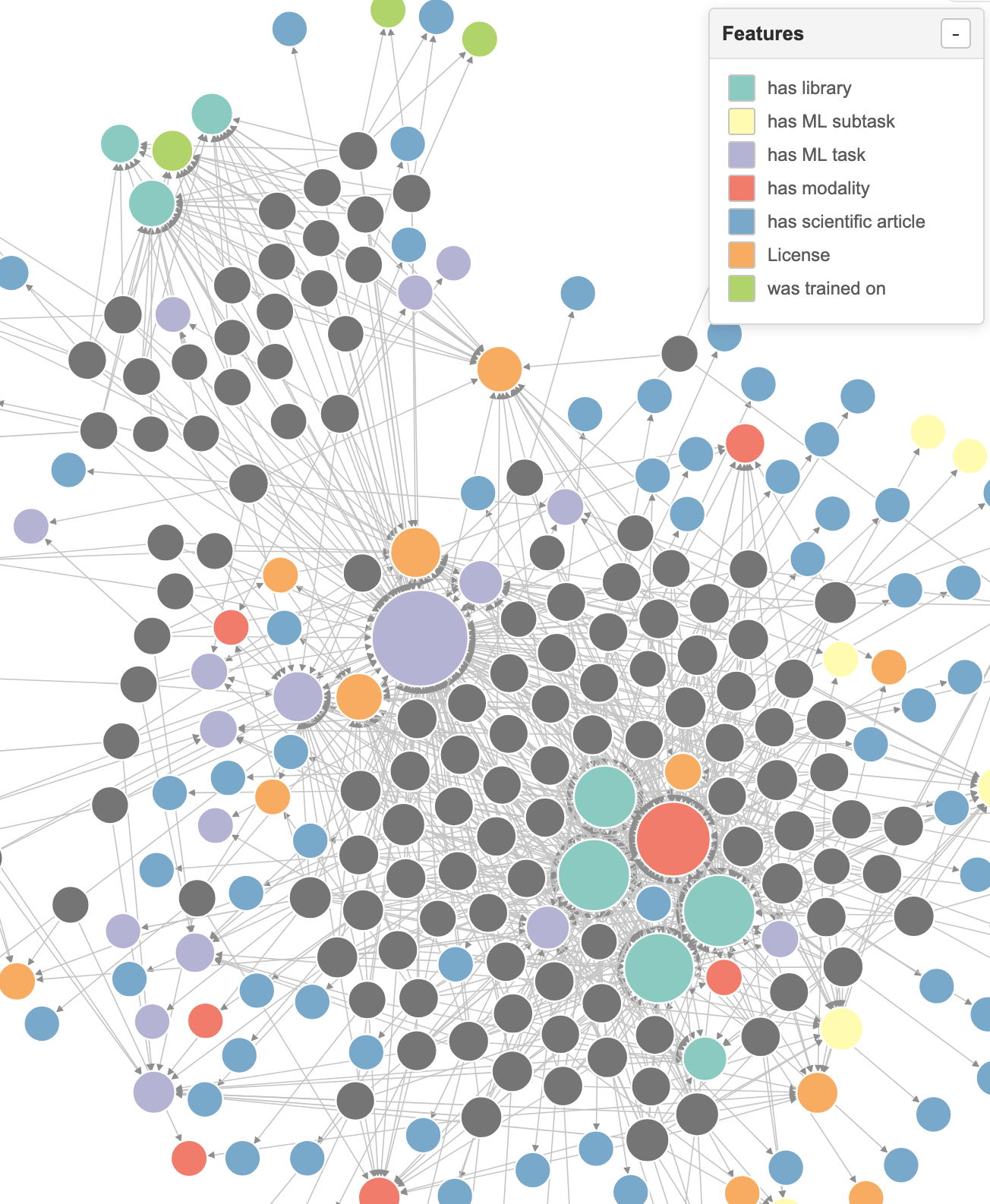}
    \caption{Visualization of \ref{cq2} results showing semantic relationships of ML resources supporting QA tasks (gray nodes). }
    \label{fig:cq2-vis}
\end{figure}

This query illustrates how the KG supports the exploration of ML ecosystems beyond simple resource retrieval. Rather than returning isolated datasets or models, it exposes the broader network of entities and relationships surrounding a task domain. The resulting graph (Fig~\ref{fig:cq2-vis}) enables practitioners to identify commonly used libraries, discover associated scientific publications (blue nodes), examine provenance and training dependencies (light green nodes), and explore how resources (gray nodes) are organized across tasks (purple and yellow nodes) and modalities (red nodes). Such ecosystem-level exploration provides contextual information that is difficult to obtain through conventional repository search interfaces and supports a more comprehensive understanding of the resources available for a given ML task.

\subsubsection{Provenance relationships between ML resources}

This scenario illustrates how Datalens supports the exploration of provenance relationships between ML resources, as captured by \ref{cq3}. Listing~\ref{lst:cq3-sparql} presents a SPARQL query retrieving models together with their provenance links. Specifically, it exploits the \texttt{prov:wasDerivedFrom} property to capture derivation relationships between models and the \texttt{dlo:wasTrainedOn} property to identify the datasets used for model training. By combining these complementary relationships, the query supports the exploration of resource lineage, revealing how models evolve through derivation and how they are connected to the datasets on which they were trained. In this scenario, we focus on highly downloaded models, restricting the results to resources with at least 10,000 downloads. The query returned 931 provenance relationships matching these criteria.

\begin{figure*}[!h]
    \centering
    \includegraphics[width=\linewidth]{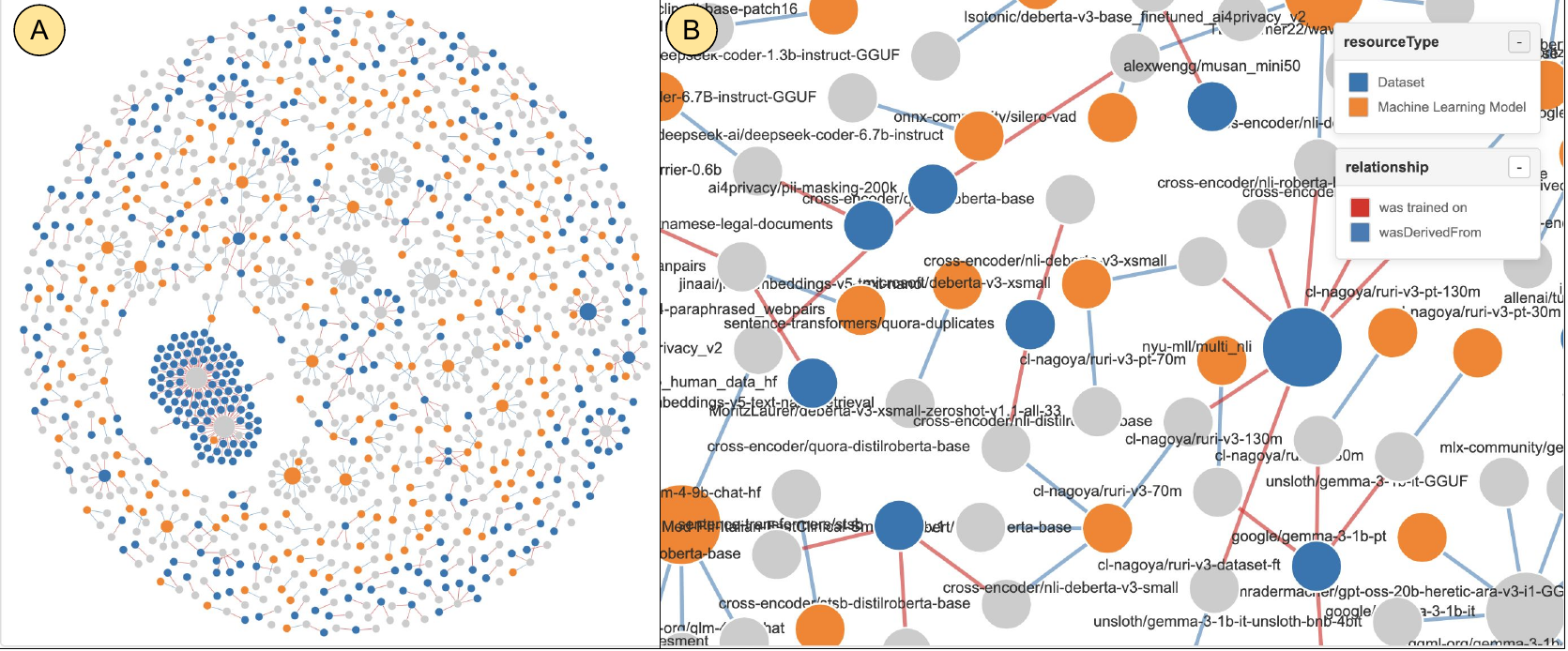}
    \caption{Visualization of \ref{cq3} query results, showing the relationship between models and datasets in the KG. A closer look (right) reveal whether the relationship refer to training or derivation.}
    \label{fig:cq3-vis}
\end{figure*}

\begin{lstlisting}[style=sparqlStyle, caption={SPARQL query to retrieve provenance relationships between models.}, label={lst:cq3-sparql}]
SELECT * WHERE {
    ?model a dlo:Model ; 
        dcterms:identifier ?modelName ; 
        dcat:landingPage ?modelUrl ; 
        dlo:downloadCount ?downloads ;
        ?rel ?resource .
    
    # Relationships of interest
    VALUES ?rel { 
        prov:wasDerivedFrom 
        dlo:wasTrainedOn 
    } 

      ?rel rdfs:label ?relationship. 
      ?resource dc:identifier ?resourceName .
      
    # Focus on highly downloaded models
    FILTER (?downloads > 10000)    
}
\end{lstlisting}

%The query illustrates how provenance information represented in the KG supports the exploration of resource evolution and reuse within the ML ecosystem. Through these semantic relationships, users can identify models derived from previous models, for instance through fine-tuning or merging operations, as well as the datasets used during training processes. In this implementation, CQ2 focuses on highly downloaded models, restricting the results to resources with at least 10K downloads. The query returned 931 provenance relationships matching these criteria.

Figure~\ref{fig:cq3-vis} presents a graph-based visualization of the query results. Gray nodes represent the queried models, while colored nodes correspond to the resources on which they depend, namely training datasets (blue nodes) and parent models from which they derive (orange nodes). This visual distinction emphasizes the provenance relationships originating from each queried model, facilitating the exploration of both training dependencies and model derivation chains. The visualization further distinguishes the type of relationship through link colors: red links represent training relationships between models and datasets, while blue links indicate derivation relationships between models (Fig.~\ref{fig:cq3-vis}B). The visualization reveal trends concerning training relationships (Fig.~\ref{fig:cq3-vis}A), for instance, we observe that two models were trained on a relatively large number of datasets, whereas most models appear to be trained on a single dataset.

\subsubsection{Community Adoption} 

This scenario illustrates how Datalens supports the discovery of ML resources based on community adoption indicators, as captured by \ref{cq4}. Listing~\ref{lst:cq4-sparql} presents a SPARQL query retrieving ML resources together with their download and like counts, as well as their associated modalities, while filtering out resources with fewer than 100 downloads. The query returned 36,239 resources.

\begin{lstlisting}[style=sparqlStyle, caption={SPARQL query retrieving ML resources together with community adoption indicators.}, label={lst:cq4-sparql}]
SELECT * WHERE {
    ?resource 
        dlo:downloadCount ?downloads ; 
        dlo:likesCount ?likes .
     
    ?resource dcat:landingPage ?url ; 
        dlo:hasModality [ 
            skos:prefLabel ?modality ] .

    # Keep only sufficiently adopted resources 
    FILTER (?downloads > 100) 
}
\end{lstlisting}

\begin{figure}[!h]
    \centering
    \includegraphics[width=\linewidth]{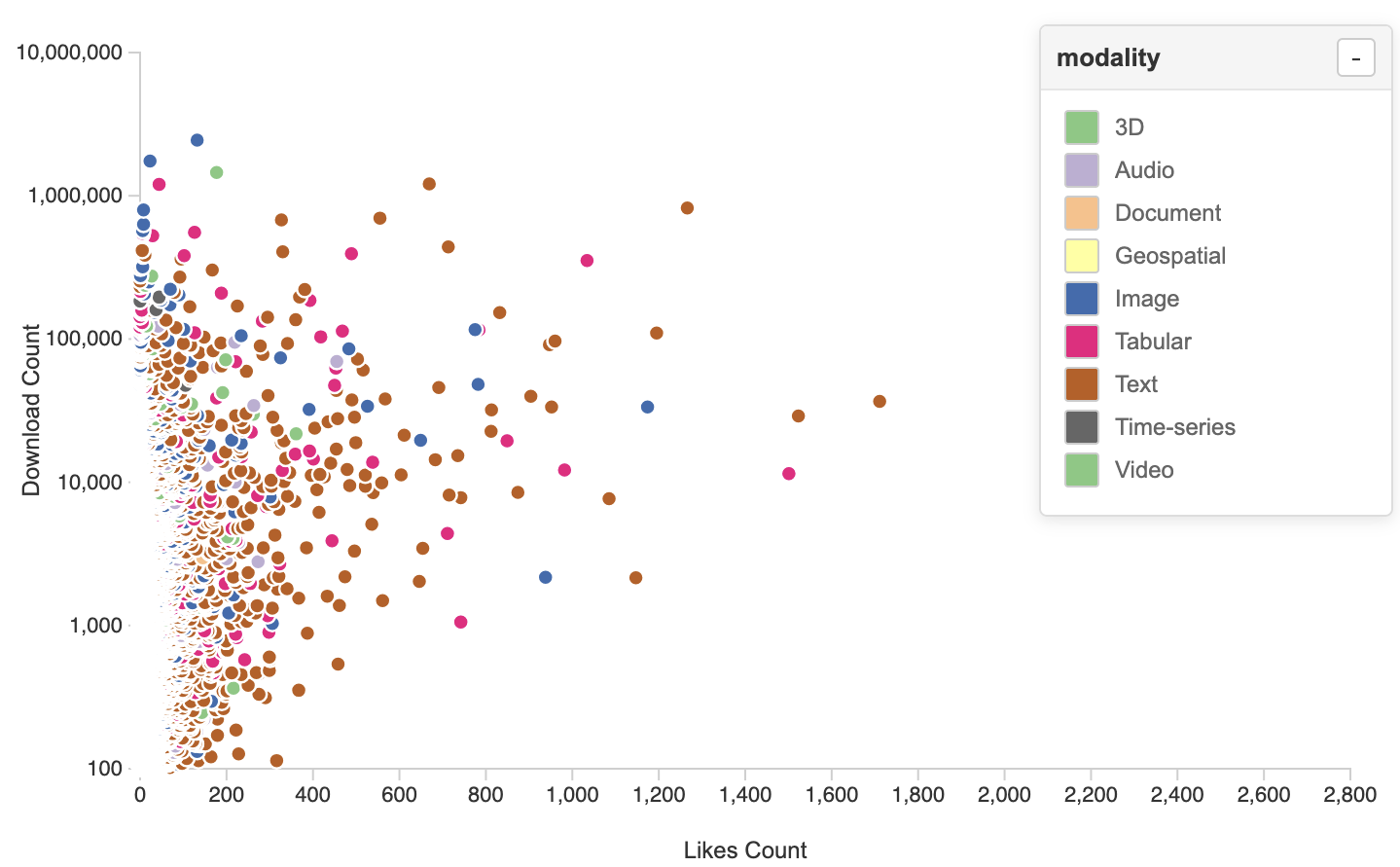}
    \caption{Visualization of \ref{cq4} results showing the distribution of ML resources according to their popularity measured in terms of downloads and likes.}
    \label{fig:cq4-vis}
\end{figure}

Figure~\ref{fig:cq4-vis} presents the resulting distribution of resources according to their download and like counts. The visualization highlights a small number of highly adopted resources (downloads $\geq$ 1M) and reveals a weak relationship between downloads and likes, suggesting that community endorsement does not necessarily reflect actual resource usage. By integrating these Web-native usage indicators with semantic metadata, Datalens enables practitioners to identify widely adopted resources while simultaneously considering other selection criteria, such as tasks, provenance, licenses, or software libraries.

\subsubsection{Repository Analytics}

This scenario illustrates how Datalens supports repository-level analytics by characterizing the availability of semantic metadata, as captured by \ref{cq4}. To quantify metadata coverage, we executed a series of SPARQL aggregation queries measuring the presence of the main semantic properties across datasets and models. The results are summarized in Table~\ref{tab:kg-relationships}. The analysis reveal substantial variations in metadata completeness. While basic descriptive information such as creators and publication dates is systematically available, many metadata dimensions remain sparsely populated. Task annotations are available for only 12.88\% of datasets and 31.71\% of models, while sub-task information covers less than 1\% of datasets and is absent for models. Similarly, only 6.82\% of models expose training dataset information, and links to academic publications remain limited for datasets (3.16\%).

\begin{table}[!h]
    \centering
    \caption{Metadata coverage in the KG. Percentages computed over 968,167 datasets and 2,812,643 models.}
    \begin{tabular}{lcc}
    \hline
    Property & Dataset & Model \\
    \hline
    Creator & 100\% & 100\% \\
    Issued & 100\% & 100\% \\
    Description & 26.3\% & -- \\
    License & 20.8\% & 23.6\% \\
    Language & 9.6\% & 25.3\% \\
    Task & 12.9\% & 31.7\% \\
    Sub-task & 0.8\% & -- \\
    Modality & 59.7\% & 0.32\% \\
    Library & 59.7\% & 61.7\% \\
    Publication & 3.2\% & 21.3\% \\
    Training data & -- & 6.8\% \\
    Derivation & -- & 25.9\% \\
    \hline
    \end{tabular}
    \label{tab:kg-relationships}
\end{table}

\section{Discussion and Future Work}
\label{sec:discussion}

The results demonstrate the potential of Semantic Web technologies to support the semantic discovery, exploration, and analysis of ML resources published in large-scale Web repositories. By relying on RDF standards and controlled vocabularies, Datalens provides a unified semantic representation of heterogeneous metadata while explicitly capturing relationships between datasets, models, tasks, provenance information, and external resources. Beyond supporting multi-criteria resource discovery, the exploration scenarios demonstrate how semantic representations enable provenance exploration, repository analytics, and navigation across interconnected Web resources, revealing adoption patterns, metadata coverage, and limitations that may affect resource transparency, reproducibility, and reuse. Datalens complements existing Web repository interfaces by supporting exploratory access to semantically interconnected resources rather than isolated search results.

Consistent with observations from the literature~\cite{paullada2021data}, our analysis also revealed important limitations in the completeness of metadata available in current ML repositories, particularly regarding tasks, provenance information, licensing conditions, and links to scientific publications. While Datalens does not address these limitations directly, the KG provides a structured framework for exposing and quantifying metadata gaps at repository scale. Since the KG relies on metadata exposed by the source repositories, these limitations directly affect the richness of the resulting representation. Future work will therefore focus on enriching resource descriptions through the automatic extraction of metadata from model cards, dataset documentation, and external sources using NLP and information extraction techniques.

The current scope of the KG is limited to resources collected from Hugging Face. Future work will extend Datalens to support semantic integration and exploration across multiple Web repositories, such as Kaggle, OpenML, Papers with Code, enabling cross-platform discovery of ML resources. Such integration would also facilitate the identification of duplicated, related, or complementary resources across platforms and contribute to metadata completion through semantic alignment.

While Datalens focuses on supporting the discovery and exploration of ML resources, its semantic model could be extended to represent additional aspects of the ML lifecycle. In particular, future work will investigate alignments with existing vocabularies such as ML-Schema and MLSO to incorporate richer descriptions of model architectures, training configurations, evaluation procedures, hardware requirements, and experimental workflows. Such extensions would support more advanced discovery, exploration, and comparison scenarios while preserving interoperability with existing Semantic Web resources.

The proposed semantic representation also provides a foundation for broader Linked Open Data integration. While the current KG already captures links to scientific publications through bibliographic identifiers and publisher URLs, future work will investigate interlinking with existing scholarly knowledge graphs and bibliographic infrastructures, including Linked Papers with Code and OpenAlex. Such connections would enrich ML resource descriptions with complementary scholarly metadata while enabling analyses spanning both Web-based ML repositories and the scientific ecosystem from which these resources originate.

Finally, while the exploration scenarios demonstrate the expressive capabilities of the KG, the practical benefits for ML practitioners remain to be evaluated. Future work will therefore investigate user-centered exploration interfaces and conduct comparative studies to assess whether semantic exploration interfaces improve resource discovery, understanding, and selection when compared with existing repository search mechanisms.

\section{Conclusion}
\label{sec:conclusion}

This paper presented Datalens, a semantic framework supporting the discovery, exploration, and analysis of ML resources published in Web repositories. Datalens relies on an OWL ontology, a SKOS thesaurus, and a KG integrating heterogeneous metadata describing datasets and models from the Hugging Face repository while explicitly representing tasks, provenance relationships, usage indicators, and scholarly references. Through a set of exploration scenarios, we demonstrated how it supports multi-criteria resource discovery, provenance exploration, navigation across interconnected ML resources, community adoption analysis, and repository-level analytics. Beyond illustrating the capabilities of the proposed approach, our analyses revealed important limitations in the completeness of metadata currently available in large-scale ML repositories, showing how KGs can also support the characterization of repository contents and metadata quality. We believe that Datalens provides a foundation for the next generation of Web-based ML resource repositories by enabling richer resource discovery, exploratory navigation, cross-repository integration, and metadata enrichment. For the sake of reproducibility and reuse, all data and methods used in this work are publicly available at \url{https://anonymous.4open.science/r/datalens-1B24}.

\section*{\uppercase{Acknowledgements}}

% Should be placed before the references section without numbering. To do so please use the following command:
% \textit{$\backslash$section*\{ACKNOWLEDGEMENTS\}}
% \begin{itemize}
%   \item \textbf{Conflicts of Interest:} The authors have no conflicts of interest or competing interests to declare in the context of this paper.
%   \item \textbf{Financial and other Support:} No funding was received for the work reported here.
%   \item \textbf{Author Contributions:} The authors contributed equally.
%   \item \textbf{Data Sharing:} A dataset was generated and analyzed during the current study, available at $<$url$>$.
%   \item \textbf{AI Tools:} The paper used AI tools for text correction purposes only.
% \end{itemize}

\bibliographystyle{apalike}
{\small \bibliography{references}}

\begin{thebibliography}{}

\bibitem[Castelo et~al., 2021]{castelo2021auctus}
Castelo, S., Rampin, R., Santos, A. S.~R., Bessa, A., Chirigati, F., and
  Freire, J. (2021).
\newblock Auctus: {A} dataset search engine for data discovery and
  augmentation.
\newblock {\em Proc. {VLDB} Endow.}, 14(12):2791--2794.

\bibitem[Chapman et~al., 2020]{chapman2020dataset}
Chapman, A., Simperl, E., Koesten, L., Konstantinidis, G., Ib{\'{a}}{\~{n}}ez,
  L., Kacprzak, E., and Groth, P. (2020).
\newblock Dataset search: a survey.
\newblock {\em {VLDB} J.}, 29(1):251--272.

\bibitem[Chen et~al., 2025]{chen_benchmarking_2025}
Chen, Q., Huang, K., Zhou, X., Luo, W., Cui, Y., and Cheng, G. (2025).
\newblock Benchmarking {Recommendation}, {Classification}, and {Tracing}
  {Based} on {Hugging} {Face} {Knowledge} {Graph}.
\newblock In {\em Proceedings of the 48th {International} {ACM} {SIGIR}
  {Conference} on {Research} and {Development} in {Information} {Retrieval}}.

\bibitem[Dasoulas et~al., 2024]{dasoulas2024mlsea}
Dasoulas, I., Yang, D., and Dimou, A. (2024).
\newblock {MLSea: A Semantic Layer for Discoverable Machine Learning}.
\newblock In {\em The Semantic Web}.

\bibitem[Dimitrakis et~al., 2020]{eleftherios2020survey}
Dimitrakis, E., Sgontzos, K., and Tzitzikas, Y. (2020).
\newblock A survey on question answering systems over linked data and
  documents.
\newblock {\em J. Intell. Inf. Syst.}, 55(2):233--259.

\bibitem[Färber and Lamprecht, 2023]{farber_linked_2023}
Färber, M. and Lamprecht, D. (2023).
\newblock Linked {Papers} {With} {Code}: {The} {Latest} in {Machine} {Learning}
  as an {RDF} {Knowledge} {Graph}.
\newblock arXiv:2310.20475 [cs.DL].

\bibitem[Liu et~al., 2023]{liu_taskoriented_2023}
Liu, M., Zhao, C., Peng, X., Yu, S., Wang, H., and Sha, C. (2023).
\newblock Task-{Oriented} {ML}/{DL} {Library} {Recommendation} {Based} on a
  {Knowledge} {Graph}.
\newblock {\em IEEE Transactions on Software Engineering}.

\bibitem[Menin et~al., 2026]{menin2026venus}
Menin, A., Michel, F., and Faron, C. (2026).
\newblock {VENUS: A Declarative Visualization Library for Knowledge Graph
  Exploration}.
\newblock In {\em Proceedings of the 23rd European Semantic Web Conference
  (ESWC 2026)}, Dubrovnik, Croatia.

\bibitem[Mountantonakis and Tzitzikas, 2020]{michalis2020content}
Mountantonakis, M. and Tzitzikas, Y. (2020).
\newblock Content-based union and complement metrics for dataset search over
  {RDF} knowledge graphs.
\newblock {\em {ACM} J. Data Inf. Qual.}, 12(2):10:1--10:31.

\bibitem[Paton et~al., 2023]{paton_dataset_2023}
Paton, N.~W., Chen, J., and Wu, Z. (2023).
\newblock Dataset {Discovery} and {Exploration}: {A} {Survey}.
\newblock {\em ACM Computing Surveys}.

\bibitem[Paullada et~al., 2021]{paullada2021data}
Paullada, A., Raji, I.~D., Bender, E.~M., Denton, E., and Hanna, A. (2021).
\newblock Data and its (dis)contents: {A} survey of dataset development and use
  in machine learning research.
\newblock {\em Patterns}, 2(11):100336.

\bibitem[Priyatna et~al., 2021]{priayatna2021morphxr2rml}
Priyatna, F., \textbf{Michel}, F., and Corcho, O. (2021).
\newblock frmichel/morph-xr2rml: 1.3.1.
\newblock Software.

\bibitem[{W3C}, 2013]{prov}
{W3C} (2013).
\newblock Prov-overview: An overview of the prov family of documents.
\newblock \url{https://www.w3.org/TR/prov-overview/}.
\newblock W3C Recommendation.

\bibitem[{W3C}, 2024]{dcat3}
{W3C} (2024).
\newblock Data catalog vocabulary (dcat) - version 3.
\newblock \url{https://www.w3.org/TR/vocab-dcat-3/}.
\newblock W3C Recommendation.

\bibitem[{W3C Machine Learning Schema Community Group}, 2016]{mlschema}
{W3C Machine Learning Schema Community Group} (2016).
\newblock Ml-schema documentation.
\newblock \url{https://ml-schema.github.io/documentation/ML Schema.html}.
\newblock Accessed: 2026-05-05.

\end{thebibliography}

% \section*{\uppercase{Appendix}}

% If any, the appendix should appear directly after the references without numbering, and not on a new page. To do so please use the following command: \textit{$\backslash$section*\{APPENDIX\}}

\end{document}